\documentclass[reprint, amsmath, amssymb, aps, pre, floatfix]{revtex4-2}

\usepackage{graphicx}
\usepackage{dcolumn}
\usepackage{bm}
\usepackage{hyperref}
\usepackage{xcolor}
\newcommand{\epsKT}{16} % bond strength epsilon/k_BT  (chosen from the pilot runs, Oct. 2026)

\begin{document}

\title{
Imprecise patch placement frustrates ring closure and fluidizes tetrahedral patchy-colloid networks
}

\author{Yuto Kimura}
 \email{Contact author: kimura-y@t.kagawa-nct.ac.jp}
\affiliation{National Institute of Technology (KOSEN), Kagawa Campus,\\
Chokushi-cho 355, 761-8058 Takamatsu, Kagawa, Japan.}

\date{\today}

\begin{abstract}
Synthetic patchy colloids never carry perfectly placed patches. Using Brownian dynamics simulations of particles with four sticky spots at volume fractions $\phi=0.10$--$0.20$, we study how random displacements of the patches from the ideal tetrahedral directions affect reversible patchy-colloid networks. Disorder has almost no effect as long as the angular scatter $\sigma_\theta$ of the patch directions is smaller than the angular width $\theta_b$ of a bond. Beyond this threshold it reduces the mean number of bonds per particle $\langle k\rangle$, slows down the aging of the network after a quench, shortens the bond lifetime up to sevenfold, and doubles the particle mobility. Ring statistics and equilibrium simulations compared with Wertheim's first-order perturbation theory (TPT1) identify the mechanism: in networks of ideal particles most bonds close five- and six-membered rings, which raise $\langle k\rangle$ above the TPT1 prediction, and patch disorder suppresses this ring closure. For three bond widths and all disorder strengths, the ratio of the equilibrium $\langle k\rangle$ to its TPT1 value is a linear function of the fraction of bonds in rings, and the onset of the effect scales as $\sigma_\theta\approx\theta_b$. The energy per bond is unaffected, and at a given volume fraction the mobility is a single function of $\langle k\rangle$. With effectively irreversible bonds, frustrated rings remain closed and the connectivity becomes almost insensitive to the disorder. Patch-placement disorder thus fluidizes reversible tetrahedral networks by frustrating ring closure, and the bond angular width sets the precision required for patch placement.
\end{abstract}

\maketitle

\section{Introduction}
Patchy colloids have emerged as a versatile building block for the bottom-up fabrication of sophisticated nanostructures \cite{Glotzer2007, Wang2012}. Unlike isotropic particles, patchy colloids possess localized attractive sites on their surfaces, allowing for the formation of low-density networks and specific crystalline geometries that mimic molecular architectures \cite{Bianchi2006}. Among various configurations, the tetrahedral patch geometry holds special significance in soft matter physics, as it serves as a fundamental precursor to diamond-like lattices \cite{Smallenburg2014, Neophytou2021} and stable open-network gels \cite{Bianchi2006, DeMichele2006}. Recent advances in colloidal synthesis and DNA nanotechnology have successfully realized such limited-valence interactions experimentally, enabling the macroscopic formation of equilibrium gels and "empty liquids" \cite{Biffi2013, Wang2012}. The experimental realization of photonic colloidal diamonds by He \textit{et al.} has further increased the interest in the precise control of tetrahedral valency \cite{He2020}. Simulations and theory have explored how bond flexibility, patch deformability, and transient topological defects dictate the rheological and dynamical properties of these networks \cite{Smallenburg2013, Russo2022}. The structural integrity and thermodynamic stability of these self-assembled networks are primarily governed by the valence and the precise geometric arrangement of the patches.

While the self-assembly of ideal tetrahedral configurations is well-understood through Wertheim’s thermodynamic perturbation theory and extensive Monte Carlo simulations \cite{Wertheim1984, Kern2003}, real-world colloidal synthesis---for instance by colloidal fusion or by the assembly of colloidal clusters---inevitably introduces a degree of stochasticity in patch size and location \cite{Gong2017, Wang2012}. Quantitative three-dimensional characterization of multivalent patchy colloids has revealed a spread in the number of patches per particle, a polydispersity of $10$--$15\%$ in the patch size, and broad distributions of the angles between patches~\cite{Kamp2020}; such variations are frozen in during synthesis and persist as a permanent polydispersity of the building blocks~\cite{Bianchi2017}. Previous studies have explored how bond flexibility and surface roughness affect the phase behavior and self-assembly of patchy systems \cite{Smallenburg2013, Kraft2012}. Bianchi \textit{et al.} compared patchy particles with ordered and with completely random patch arrangements and found that random arrangements lower the critical temperature and density and require a higher bond probability for the connectivity to propagate, which they attributed to correlations between adjacent bonds or to the formation of rings~\cite{Bianchi2008}. Closest to the present work, Romano, Russo, and Tanaka computed the effect of random variations of patch size, position, and strength on the crystallization of tetrahedral patchy particles and found that the thermodynamic driving force for crystallization is only weakly affected as long as the patches are displaced by less than about $20^\circ$~\cite{Romano2014}. How such disorder affects the formation, aging, and dynamics of the amorphous networks that form at low density has, to our knowledge, not been studied. To understand how these structural imperfections affect the macroscopic behavior, one must view the system through the lens of glassy dynamics and gelation. The transition from a fluid to a dynamically arrested state in colloidal systems has been extensively studied using both computer simulations and advanced theoretical frameworks, such as the self-consistent generalized Langevin equation (SCGLE) theory \cite{Ramirez2009, Juarez2007}. In typical isotropic colloidal suspensions, introducing structural disorder, such as size polydispersity, is a well-established route to suppress crystallization and access the supercooled liquid or glassy states. It is also well known that at a given control parameter, increasing polydispersity often enhances particle mobility and improves the stability of the supercooled liquid state \cite{Pusey1986, Zaccarelli2007}.

For low-valence patchy colloids that self-assemble into open networks, however, the consequences of geometric disorder are less obvious. Network formation relies on directional bonds. In sticky-spot models, the angular width of a bond is set by the ratio of the interaction range to the particle size and can be as small as a few degrees~\cite{Rovigatti2018}, so that patch displacements of the same order may already prevent a particle from satisfying all of its bonds simultaneously. A displaced patch could in principle also strain the bonds it forms and thereby weaken them. Whether patch-placement disorder mainly reduces the number of bonds, weakens the bonds that do form, or changes the way in which a network ages after its formation, has not been quantified. A further, less obvious possibility concerns the topology of the network. Tetrahedral networks contain many closed loops of bonds, and a ring can only close if the bonds along it are geometrically compatible. Wertheim's first-order thermodynamic perturbation theory (TPT1), which describes the bonding of limited-valence particles remarkably well~\cite{Wertheim1984, Bianchi2006, Russo2009}, assumes tree-like bonding and neglects rings~\cite{Tavares2012}. How the ability to close rings depends on the precision of the patch positions, and how this in turn affects the connectivity, is therefore an open question. It is also of practical importance, because it determines how precisely patches must be placed in experiments in order to obtain a well-connected tetrahedral network.

In this paper we address these questions with Brownian dynamics simulations of tetrahedral patchy colloids with reversible bonds. We introduce a dimensionless disorder parameter $\xi$ that measures the angular scatter $\sigma_\theta$ of the patch directions relative to the largest displacement $\theta_{\max}$ that preserves the identity of the four tetrahedral bonding directions, and follow the formation and aging of the network after a quench for different $\xi$ and volume fractions $\phi$. We show that disorder becomes relevant when $\sigma_\theta$ exceeds the angular width $\theta_b$ of a single bond. Beyond this threshold the attainable connectivity and its aging rate decrease, while the bond lifetime shortens and the particle mobility increases. The energy of individual bonds is unaffected, and the mobility is determined by the mean connectivity alone. The analysis of rings, together with equilibrium simulations compared with TPT1 and simulations with different bond widths, shows that disorder reduces the connectivity mainly by frustrating ring closure: the bonds that ideal particles gain by closing rings are lost first. The threshold scales with $\theta_b$, while the magnitude of the effect is set by the number of ring-closing bonds that the ideal particles can form. Patch-placement disorder thus accelerates the dynamics of the network indirectly, by limiting the connectivity that can be achieved with a frustrated bonding geometry.

\section{Model and Methods}
\label{sec:model}
\subsection{Interaction potential}
We consider $N=1000$ spherical colloids of diameter $\sigma$, each decorated with $n_p=4$ attractive sites (patches). The patches are point-like sites located at a distance $r_s = 0.4875\,\sigma$ from the particle center, i.e., slightly below the particle surface, following the ``sticky-spot'' construction commonly used for patchy colloids~\cite{Rovigatti2018}. The pair interaction between particles $i$ and $j$ is the sum of an isotropic core repulsion and site--site attractions,
\begin{equation}
U_{ij} = U_{\mathrm{H}}(r_{ij}) + \sum_{\alpha=1}^{n_p}\sum_{\beta=1}^{n_p} U_{\mathrm{p}}\bigl(r^{\alpha\beta}_{ij}\bigr),
\label{eq:Upair}
\end{equation}
where $r_{ij}=|\bm{r}_i-\bm{r}_j|$ is the center-to-center distance and $r^{\alpha\beta}_{ij} = |\bm{r}_i + r_s\hat{\bm{n}}_{i\alpha} - \bm{r}_j - r_s\hat{\bm{n}}_{j\beta}|$ is the distance between site $\alpha$ of particle $i$ and site $\beta$ of particle $j$, with $\hat{\bm{n}}_{i\alpha}$ the unit vector pointing from the center of particle $i$ to its site $\alpha$.

The core repulsion is of Hertzian form,
\begin{equation}
U_{\mathrm{H}}(r) = \epsilon_{\mathrm{H}}\left(1-\frac{r}{\sigma}\right)^{5/2}\Theta(\sigma-r),
\label{eq:UH}
\end{equation}
with $\epsilon_{\mathrm{H}} = 1.25\times10^{4}\,k_BT$, which limits the core overlap of bonded particles to about $3\%$ of $\sigma$. The site--site attraction is the smoothed square well introduced by Immink \textit{et al.}~\cite{Immink2020},
\begin{equation}
U_{\mathrm{p}}(r) = \frac{\epsilon}{2}\left[\tanh\!\left(\frac{r-w}{k}\right)-1\right] - U_{\mathrm{c}}, \qquad r<r_{\mathrm{c}},
\label{eq:Up}
\end{equation}
and $U_{\mathrm{p}}=0$ otherwise. Here $\epsilon$ is the bond energy, $w = \sigma_s/20$ the well width and $k=\sigma_s/40$ the softness of its edge, with $\sigma_s = 2r_s$. The potential is truncated at $r_{\mathrm{c}} = w + 6k = 0.195\,\sigma$ and shifted by the constant $U_{\mathrm{c}}$ so that it vanishes continuously at the cutoff; the discontinuity of the force at $r_{\mathrm{c}}$ is below $10^{-3}\epsilon/\sigma$. Compared with Ref.~\cite{Immink2020} ($k=\sigma_s/200$), the edge of the well is softened in order to keep the force bounded and to allow a stable integration of the overdamped dynamics with the time step given below.

\begin{figure*}[tb]
    \centering
    \includegraphics[width=\textwidth]{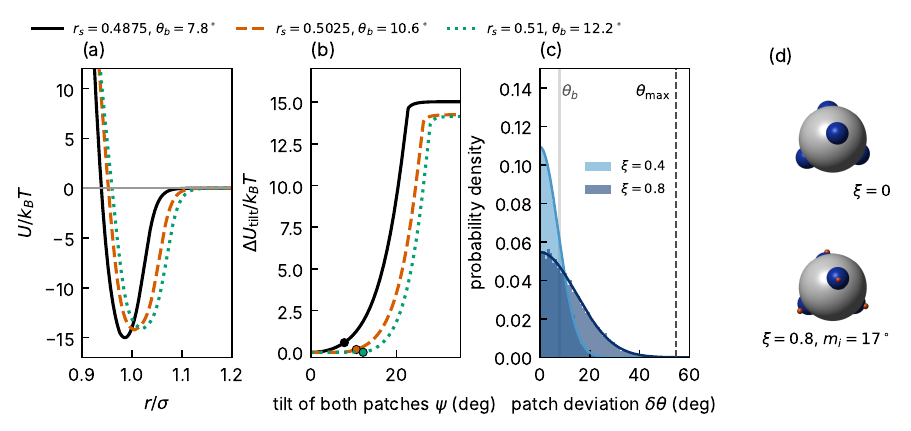}
    \caption{(Color online) Interaction model and patch-placement disorder. (a) Pair energy of two particles whose bonding sites point along the center-to-center axis, as a function of the center-to-center distance $r$ [Eqs.~\eqref{eq:UH} and \eqref{eq:Up}], for the reference model ($r_s=0.4875\,\sigma$, $\epsilon=16\,k_BT$) and the two wider-bond models of Sec.~\ref{sec:widths} ($r_s=0.5025\,\sigma$, $\epsilon=14.5\,k_BT$; $r_s=0.51\,\sigma$, $\epsilon=14.4\,k_BT$). (b) Energy cost of tilting both bonding patches by the same angle $\psi$ away from the center-to-center axis (rolling of the two particles on each other), minimized over $r$. For sites near the surface the tilt is limited mainly by the core overlap; the plateau at large $\psi$ corresponds to a broken bond. Circles mark the rms bond angle $\theta_b$ measured in dimer simulations. (c) Distribution of the patch deviation angle $\delta\theta$ in the production runs for $\xi=0.4$ and $0.8$ ($12\,000$ patches each); lines are half-normal distributions with $\sigma_\theta=\xi\theta_{\max}/3$. The gray band marks $\theta_b$ of the reference model, and the dashed line $\theta_{\max}$. (d) An ideal particle ($\xi=0$) and a particle from a run with $\xi=0.8$ whose misfit $m_i=17^\circ$ lies at the upper quartile of the misfit distribution; small orange spheres mark the ideal tetrahedral directions after optimal alignment.}
    \label{fig:model}
\end{figure*}

The attraction depends only on site--site distances, so that forces and torques are derived from a single smooth potential energy and the dynamics satisfies detailed balance. No additional angular switching function is employed. The directional character of the bond follows from the geometry: because the sites sit at $r_s\approx\sigma/2$ and $r_{\mathrm{c}}\ll\sigma$, two sites can interact only when the corresponding patch vectors point toward each other. For a bonded pair at fixed center-to-center distance $0.98\,\sigma$, a rotation of one particle by only $\approx 6^\circ$ away from the bonding axis reduces the site--site attraction to half of its maximum, so that the bonds are strongly directional. Because the sites lie close to the particle surface, bonded particles can also roll on each other while their sites stay in contact, which limits the angular freedom of a bond in addition to the range of $U_{\mathrm{p}}$. We therefore characterize the angular width of a bond directly, by the root-mean-square angle $\theta_b$ between the patch vector of a bonded site and the center-to-center axis, measured in two-particle simulations of a bonded dimer. For the present model $\theta_b = 7.8^\circ$; the energy cost of this rolling motion is shown in Fig.~\ref{fig:model}(b). Moreover, the excluded volume of the cores prevents a site from being shared by more than one partner; we have verified that no site participates in more than one bond in any of our simulations. Hence each particle can form at most $n_p=4$ bonds. The resulting pair energy is illustrated in Figs.~\ref{fig:model}(a) and \ref{fig:model}(b).

We define two particles to be bonded when at least one of their site pairs satisfies $r^{\alpha\beta}_{ij}<w$, i.e., when the site--site energy is lower than $-\epsilon/2$. This energetic criterion, rather than a center-to-center distance cutoff, is used throughout the paper to define the coordination number $k_i$ (the number of bonds of particle $i$), clusters, and bond lifetimes.

\subsection{Patch-placement disorder}
To model synthesis-induced imperfections, the patch directions of every particle are displaced at random from the ideal tetrahedral directions $\hat{\bm{n}}^{0}_{\alpha}$ ($\alpha=1,\dots,4$). For each patch of each particle independently, we draw a deviation angle $\alpha$ from a normal distribution with zero mean and standard deviation $\sigma_\theta$ and a rotation axis uniformly distributed on the unit circle perpendicular to $\hat{\bm{n}}^{0}_{\alpha}$; the patch vector is then rotated by $\alpha$ around this axis. The angle $\delta\theta = |\alpha|$ between the actual and ideal patch directions thus follows a half-normal distribution with mean $\sigma_\theta\sqrt{2/\pi}$, and the direction of the displacement is isotropic. The patch geometry of each particle is quenched, i.e., fixed in the body frame throughout the simulation, and differs from particle to particle.

The amount of disorder is measured relative to the geometry of the ideal tetrahedron. Neighboring patches are separated by the angle $\arccos(-1/3)\approx109.47^\circ$, and we denote by $\theta_{\max} = \tfrac12\arccos(-1/3)\approx 54.7^\circ$ half of this separation. As long as every patch is displaced by less than $\theta_{\max}$, each patch remains closer to its own ideal direction than to that of any other patch, so that the identity of the four bonding directions is preserved. We define the dimensionless disorder parameter $\xi$ through
\begin{equation}
\sigma_\theta = \frac{\xi\,\theta_{\max}}{3},
\label{eq:xi}
\end{equation}
so that $\xi=1$ corresponds to $3\sigma_\theta = \theta_{\max}$. We study $\xi \in \{0, 0.2, 0.4, 0.6, 0.8\}$, i.e., $\sigma_\theta$ up to $14.6^\circ$, and in the supplementary runs of Sec.~\ref{sec:widths} also $\xi=1.0$ ($\sigma_\theta=18.2^\circ$). For $\xi=0.8$, the probability that a single patch exceeds $\theta_{\max}$ is $1.8\times10^{-4}$ (less than one patch out of the $4000$ patches of a sample on average); for $\xi=1.0$ it is $2.7\times10^{-3}$. The distribution of $\delta\theta$ for $\xi = 0.8$ is shown in Fig.~\ref{fig:model}(c), and Fig.~\ref{fig:model}(d) contrasts an ideal particle with a strongly disordered one. It is worth noting that the typical displacement at large $\xi$ exceeds the angular width of a single bond ($\theta_b=7.8^\circ$, see above): a strongly disordered particle can still bond through each of its patches individually, but generally cannot satisfy four ideal tetrahedral bonds simultaneously.

\subsection{Equations of motion}
The particles evolve according to overdamped translational and rotational Langevin equations,
\begin{align}
\frac{d\bm{r}_i}{dt} &= \frac{D_t}{k_BT}\bm{F}_i + \sqrt{2D_t}\,\bm{\eta}^{t}_i(t), \label{eq:langevin_trans}\\
\bm{\omega}_i &= \frac{D_r}{k_BT}\bm{T}_i + \sqrt{2D_r}\,\bm{\eta}^{r}_i(t), \label{eq:langevin_rot}
\end{align}
where $\bm{F}_i = -\partial U/\partial\bm{r}_i$ and $\bm{T}_i = \sum_\alpha r_s\hat{\bm{n}}_{i\alpha}\times\bm{f}_{i\alpha}$ are the force and torque acting on particle $i$ ($\bm{f}_{i\alpha}$ being the total force on site $\alpha$), $\bm{\omega}_i$ is the angular velocity of particle $i$, and $\bm{\eta}^{t}_i$, $\bm{\eta}^{r}_i$ are independent Gaussian white noises with $\langle \eta^{a}_{i\mu}(t)\eta^{b}_{j\nu}(t')\rangle = \delta_{ab}\delta_{ij}\delta_{\mu\nu}\delta(t-t')$. Hydrodynamic interactions are neglected. The translational and rotational diffusion coefficients obey the Stokes--Einstein--Debye ratio for a sphere, $D_r = 3D_t/\sigma^2$.

We use $\sigma$ as the unit of length, $k_BT$ as the unit of energy, and $\tau = \sigma^2/D_t$ as the unit of time. The orientations are represented by unit quaternions. Equations~\eqref{eq:langevin_trans} and \eqref{eq:langevin_rot} are integrated with the Euler--Maruyama scheme; at each step the orientation of particle $i$ is updated by the finite rotation of angle $|\Delta\bm{\phi}_i|$ about $\Delta\bm{\phi}_i/|\Delta\bm{\phi}_i|$, where $\Delta\bm{\phi}_i = \bm{\omega}_i\Delta t$. The time step is $\Delta t = 10^{-5}\tau$. We verified with two-particle simulations that the bond lifetime and the bond-length distribution are unchanged within statistical errors when $\Delta t$ is halved, while a systematic shortening of bond lifetimes appears for $\Delta t \geq 2\times10^{-5}\tau$.

In the production runs the bond strength is fixed to $\epsilon = \epsKT\,k_BT$. At this strength an isolated bond is reversible but long lived: the mean lifetime of a bond in an isolated dimer, measured from bond formation to the complete separation of the two particles, is $8$--$10\,\tau$, and in the network bonds survive for tens of $\tau$, so that bonds break and reform on the time scales accessible to the simulation. Preliminary runs at $\epsilon = 20$ and $24\,k_BT$ showed that more than $95\%$ of the bonds present at $t_w=10\,\tau$ are still intact $25\,\tau$ later, i.e., the network is effectively irreversible on the simulated time scale; we therefore chose $\epsilon=\epsKT\,k_BT$ to study a network whose topology can relax. For comparison, we also performed runs with $\epsilon=20\,k_BT$ at $\phi=0.15$ for all $\xi$ (three runs each, same protocol), which are discussed in Appendix~\ref{app:e20}.

\subsection{Simulation protocol}
The particles are placed in a cubic box of side $L$ with periodic boundary conditions. The box size is set by the volume fraction $\phi = N\pi\sigma^3/(6L^3)$, and we study $\phi \in \{0.10, 0.15, 0.20\}$, a low-density regime in which tetrahedral patchy particles are expected to form open networks~\cite{Bianchi2006,Russo2022}.

Initial configurations are generated by placing the particles at random positions with random orientations. The system is first equilibrated for $5\times10^{5}$ steps ($5\,\tau$) at an elevated temperature $T_{\mathrm{high}} = 12.5\,T$ (i.e., $\epsilon/k_BT_{\mathrm{high}} \approx 1.3$ for $\epsilon=\epsKT\,k_BT$), where bonding is negligible and the initial overlaps relax. During this stage the friction coefficients are kept fixed, so that $D_t$ and $D_r$ scale proportionally to the temperature. At time $t_w = 0$ the system is instantaneously quenched to the target temperature $T$, and the subsequent evolution is followed for $2\times10^{7}$ steps ($200\,\tau$). Because the system does not reach equilibrium within this time, all dynamical quantities are reported as functions of both the lag time $t$ and the waiting time $t_w$ elapsed since the quench.

Configurations are stored on a logarithmic-like schedule: every $10^{-3}\tau$ during the first $0.1\,\tau$ after the quench, followed by coarser intervals, and three dense windows starting at waiting times $t_w = 10$, $40$, and $140\,\tau$. Within each window configurations are stored every $10^{-3}\tau$ for the first $\tau$ and every $2\times10^{-2}\tau$ ($10^{-1}\tau$ in the supplementary runs of Sec.~\ref{sec:widths} and Appendix~\ref{app:e20}) for the following $50\,\tau$. Two-time quantities $A(t_w+t, t_w)$ are averaged over $50$ time origins within the first $\tau$ of each window. For each state point $(\xi,\phi)$ we perform $3$ independent runs with different realizations of the patch disorder and of the initial condition; error bars represent the standard error over these runs.

Simulation snapshots were rendered with Blender (http://www.blender.org).

\subsection{Models with different bond widths and equilibrium runs}
\label{sec:widths}
To test the role of the bond width, we performed two sets of supplementary simulations at $\phi=0.15$ with $\xi\in\{0,0.2,0.4,0.6,0.8,1.0\}$ and two independent runs per state point. The angular width of a bond is varied through the site radius, $r_s = 0.4875$, $0.5025$, and $0.51\,\sigma$, while the well parameters $w$ and $k$ are kept at the values of the reference model. Moving the sites outward lets bonded particles roll further on each other and increases the bond width to $\theta_b = 7.8^\circ$, $10.6^\circ$, and $12.2^\circ$, respectively. (Changing $w$ instead proved impractical: narrower wells make the force too stiff for the time step, and wider wells change $\theta_b$ only weakly.) We verified that no site forms more than one bond in any of these models.

\textit{Aging runs.} For the two wider models we chose $\epsilon=14.5$ and $14.4\,k_BT$, respectively, such that the lifetime of an isolated dimer bond is the same as in the reference model within the statistical uncertainty of the dimer simulations ($6$--$11\,\tau$). These runs follow the protocol of the production runs ($200\,\tau$ after the quench, analysis windows at $t_w=10$, $40$, and $140\,\tau$). The reference model was run at $\xi=1.0$ as well.

\textit{Equilibrium runs.} At $\epsilon=16\,k_BT$ the networks do not reach equilibrium within the simulated time. To obtain equilibrium networks we used weaker bonds, $\epsilon = 15.0$, $13.0$, and $12.6\,k_BT$ for $r_s=0.4875$, $0.5025$, and $0.51\,\sigma$. These values were chosen such that the three models have nearly the same TPT1 bonding volume $\Delta$ (Sec.~\ref{sec:observables}), $\Delta = 0.88$, $0.85$, and $0.92\,\sigma^3$, and hence nearly the same TPT1 connectivity, $\langle k\rangle_{\rm TPT1} = 1.81$, $1.79$, and $1.85$. Each run is followed for $100\,\tau$ after the quench. The bond lifetimes in these systems are $4$--$14\,\tau$, and $\langle k\rangle$ shows no drift after $t_w\approx20\,\tau$: the change of $\langle k\rangle$ between $t_w=50$--$75\,\tau$ and $75$--$100\,\tau$ is $-0.001\pm0.026$ (mean and standard deviation over the $36$ runs). Equilibrium averages are taken over $t_w=50$--$100\,\tau$, and two-time quantities are computed in a window starting at $t_w=50\,\tau$.

\subsection{Observables}
\label{sec:observables}
\textit{Connectivity.} Bonds are identified with the energetic criterion of Sec.~\ref{sec:model}. The coordination number $k_i$ of particle $i$ is its number of bonds, and $\langle k\rangle$ is its average over all particles. Clusters are the connected components of the bond network; a cluster is called percolating when, after unfolding the periodic images along its bonds, it connects a particle to one of its own periodic images. The bond angle $\theta$ is the angle between the center-to-center vectors of two bonds formed by the same particle.

\textit{Rings and particle misfit.} For every bond $ij$ we determine the smallest ring that contains it, i.e., one plus the length of the shortest path between $i$ and $j$ in the bond network with the bond $ij$ removed. Rings with more than $10$ members are not searched for; bonds without a ring of up to $10$ members are called ring-free. The quenched shape of particle $i$ is characterized by its misfit $m_i$, the root-mean-square deviation of the six angles between its four patch vectors from the tetrahedral angle $109.47^\circ$. Ring and misfit statistics are averaged over configurations at $t_w=180$--$200\,\tau$ for the aging runs and $t_w=80$--$100\,\tau$ for the equilibrium runs.

\textit{Wertheim theory.} We compare the equilibrium connectivity with Wertheim's first-order thermodynamic perturbation theory (TPT1)~\cite{Wertheim1984, Russo2009}. For $n_p=4$ identical sites at number density $\rho=6\phi/(\pi\sigma^3)$, the fraction $X$ of unbonded sites follows from $X = 1/(1 + n_p\rho\, g_c\Delta X)$, and $\langle k\rangle_{\rm TPT1} = n_p(1-X)$. The bonding volume $\Delta$ of one site pair is the integral of the site--site Mayer function $\exp[-U_{\mathrm{p}}/k_BT]-1$, weighted by the Boltzmann factor of the core repulsion and averaged over the orientations of the two particles, which we evaluate by Monte Carlo integration; $g_c$ is the Carnahan--Starling contact value of the hard-sphere radial distribution function. Because TPT1 treats every pair of sites independently, it predicts no dependence on the patch disorder, and it neglects bonds that close rings~\cite{Tavares2012}.

\textit{Bond kinetics.} The intermittent bond autocorrelation function
\begin{equation}
C_B(t_w+t,t_w) = \frac{\sum_{\langle ij\rangle} n_{ij}(t_w)\,n_{ij}(t_w+t)}{\sum_{\langle ij\rangle} n_{ij}(t_w)},
\label{eq:CB}
\end{equation}
where $n_{ij}(t)=1$ if particles $i$ and $j$ are bonded at time $t$ and $0$ otherwise, is the fraction of the bonds present at $t_w$ that are also present at $t_w+t$. We characterize its decay by fitting a stretched exponential $C_B=\exp[-(t/\tau_B)^{\beta}]$ for $t\geq0.05\,\tau$, which defines the bond lifetime $\tau_B$. Two-time quantities are evaluated for lag times up to $t=25\,\tau$; when $\tau_B$ exceeds this range, it is obtained by extrapolation of the fit and should be regarded as an estimate.

\textit{Particle dynamics.} The mean squared displacement (MSD) $\langle\Delta r^2(t_w+t,t_w)\rangle$ is computed from the unwrapped center positions. Local structural relaxation is probed by the overlap function $Q_a(t_w+t,t_w) = N^{-1}\sum_i\Theta(a-|\bm{r}_i(t_w+t)-\bm{r}_i(t_w)|)$ with $a=0.3\,\sigma$ or $1.0\,\sigma$, and dynamical heterogeneity by the four-point susceptibility $\chi_4 = N[\langle Q_a^2\rangle-\langle Q_a\rangle^2]$~\cite{Lacevic2003, Berthier2011}. The fluctuations are evaluated over the $50$ time origins of each window for every run, and $\chi_4$ is then averaged over the runs.

\textit{Software.} A generative AI tool assisted with revising and checking the simulation code and with writing the scripts used for the data analysis and for plotting; all code was checked and validated by the author.

\section{Results}

\subsection{Network formation and the disorder threshold}

\begin{figure}[tb]
    \centering
    \includegraphics[width=\columnwidth]{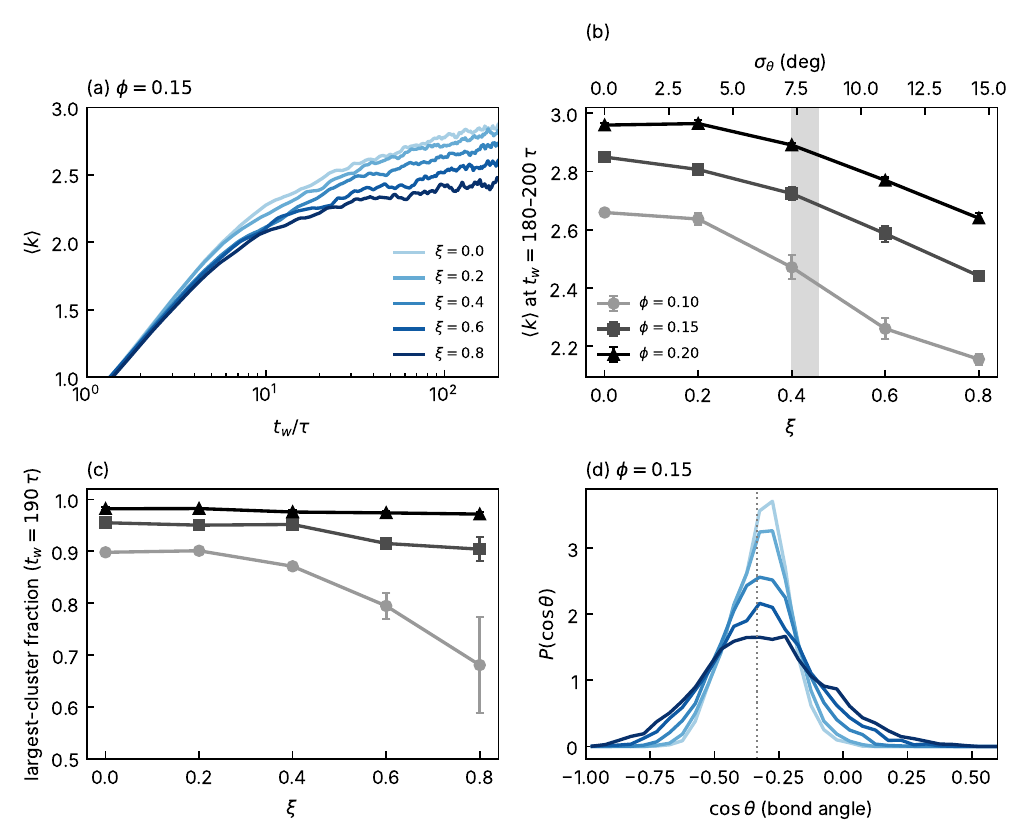}
    \caption{Structure of the networks. (a) Mean number of bonds per particle $\langle k\rangle$ as a function of the waiting time $t_w$ after the quench at $\phi=0.15$ (running average over $0.2\,\tau$; average over three runs). (b) $\langle k\rangle$ averaged over $t_w=180$--$200\,\tau$ as a function of the disorder parameter $\xi$ (bottom axis) and of the angular scatter $\sigma_\theta$ of the patch directions (top axis). The gray band marks the bond angular width $\theta_b=7.8^\circ$. (c) Fraction of particles in the largest cluster at $t_w=190\,\tau$. (d) Bond-angle distribution $P(\cos\theta)$ at $\phi=0.15$ and $t_w=190\,\tau$ (colors as in (a)); the dotted line marks the tetrahedral angle. Error bars are standard errors over three independent runs.}
    \label{fig:structure}
\end{figure}

After the quench, bonds form rapidly: $\langle k\rangle$ exceeds $2$ within about $10\,\tau$ at $\phi=0.15$ and $0.20$, and within a few tens of $\tau$ at $\phi=0.10$ [Fig.~\ref{fig:structure}(a)]. Bond formation then slows down markedly but does not stop: $\langle k\rangle$ continues to grow approximately logarithmically in $t_w$ up to the end of the simulations, and none of the systems reaches a steady state within $200\,\tau$. The network therefore ages, and we report all quantities as functions of $t_w$.

Disorder affects this process only beyond a threshold. Up to $\xi=0.2$ ($\sigma_\theta=3.7^\circ$), the time evolution of $\langle k\rangle$ follows that of the ideal system closely; at the latest waiting times the difference is below $2\%$ at all densities. For larger $\xi$, the curves separate from that of the ideal system at $t_w\approx5$--$10\,\tau$, and the gap grows with $t_w$. At the latest waiting times, $\langle k\rangle$ decreases from $2.66$ to $2.16$ at $\phi=0.10$, from $2.85$ to $2.44$ at $\phi=0.15$, and from $2.96$ to $2.64$ at $\phi=0.20$ when $\xi$ increases from $0$ to $0.8$ [Fig.~\ref{fig:structure}(b)]. The decrease sets in between $\xi=0.2$ and $0.4$ ($\sigma_\theta=3.7^\circ$ and $7.3^\circ$), i.e., when $\sigma_\theta$ approaches the angular width of a bond, $\theta_b=7.8^\circ$ (Sec.~\ref{sec:model}); the dependence of this threshold on $\theta_b$ is examined in Sec.~\ref{sec:res_widths}. This threshold has a simple geometric interpretation. A particle whose patches are displaced by less than the bond width can form all four bonds of a tetrahedral environment by small rotations, whereas larger displacements make it impossible to satisfy the four bonds simultaneously; the particle can still bond through each patch individually, but some of its patches remain unpaired. As shown in Sec.~\ref{sec:rings}, the bonds that are lost are predominantly those that would close rings. Disorder also slows down the aging of the connectivity: the growth rate $d\langle k\rangle/d\ln t_w$ between $t_w=50$ and $200\,\tau$ decreases from $0.25$ to $0.13$ at $\phi=0.10$, from $0.15$ to $0.10$ at $\phi=0.15$, and from $0.11$ to $0.05$ at $\phi=0.20$ between $\xi=0$ and $0.8$.

\begin{figure*}[tb]
    \centering
    \includegraphics[width=\textwidth]{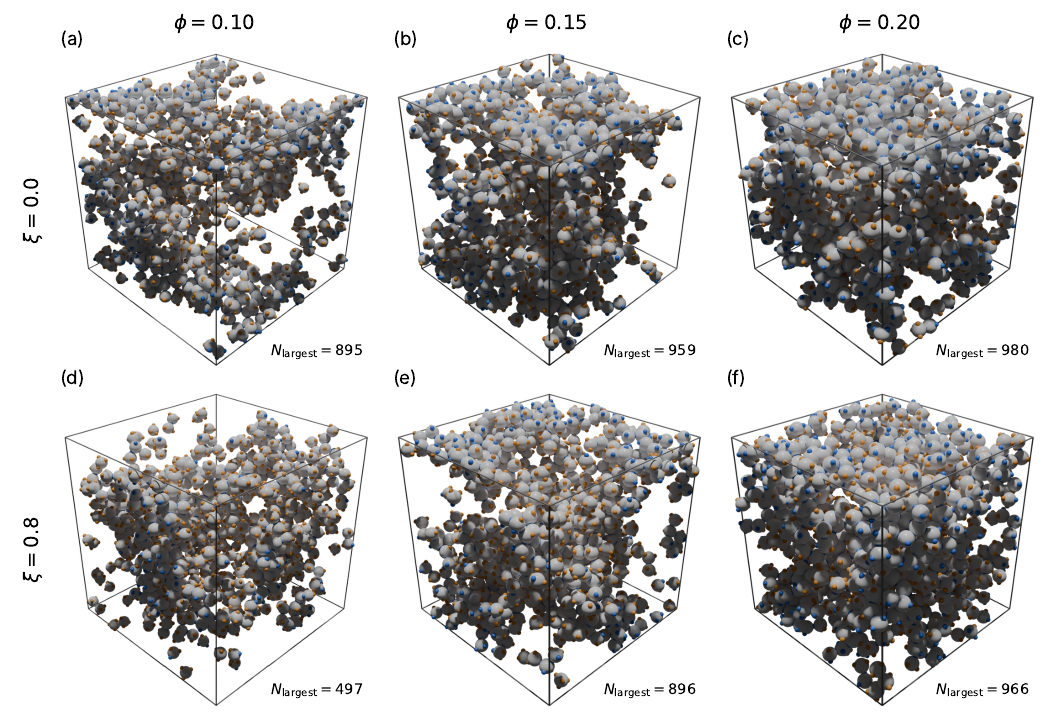}
    \caption{(Color online) Snapshots at $t_w=190\,\tau$ for $\phi=0.10$, $0.15$, and $0.20$ (columns) and $\xi=0$ (a)--(c) and $\xi=0.8$ (d)--(f), one run each. Particle cores are gray; patch sites are shown in blue when they are bonded and in orange when they are unbonded. $N_{\rm largest}$ is the number of particles in the largest cluster. Rendered with Blender.}
    \label{fig:snapshots}
\end{figure*}

The loss of bonds has different consequences at different densities [Fig.~\ref{fig:structure}(c)]. Snapshots of the networks are shown in Fig.~\ref{fig:snapshots}. At $\phi=0.15$ and $0.20$, the largest cluster contains about $90\%$ or more of the particles and percolates in all runs for every $\xi$. At $\phi=0.10$, the ideal network also percolates, but its largest cluster shrinks from $90\%$ to $68\%$ of the particles at $\xi=0.8$, and it percolates in only two of the three runs; in the run shown in Fig.~\ref{fig:snapshots}(d), the largest cluster contains only $497$ particles and the network has broken up into several clusters. This suggests that disorder shifts the percolation threshold of the network to higher volume fractions; its effect on the global connectivity is strongest in the most dilute system. The growth and percolation of the networks of ideal particles after the quench, including a comparison with $N=8000$, are analyzed in a separate report~\cite{Kimura2026emses}. There, the networks are found to percolate at a bond probability well above the Flory--Stockmayer gel point because the bonds are spatially correlated; this contrasts with the irreversible aggregation of asymmetric patchy ellipsoids at a higher volume fraction, for which the mean-field description was found to be accurate~\cite{Corezzi2008}. The snapshots also show the larger number of unbonded patches in the disordered networks: at $\phi=0.10$, $47\%$ of the patches are unbonded at $\xi=0.8$ compared with $34\%$ at $\xi=0$, and at $\phi=0.20$, $35\%$ compared with $25\%$.

The local geometry of the network reflects the disorder of the building blocks [Fig.~\ref{fig:structure}(d)]. The bond-angle distribution is peaked at the tetrahedral angle for all $\xi$, but its standard deviation increases from $7.0^\circ$ at $\xi=0$ to $14.8^\circ$ at $\xi=0.8$ ($\phi=0.15$). If the bond directions simply followed the patch directions, the displacement of two patches would add a contribution $\sigma_\theta$ to the spread of the angle between them, giving $(7.0^2+14.6^2)^{1/2}\approx16^\circ$ at $\xi=0.8$. The measured width is only slightly smaller, indicating that the network largely inherits the quenched geometry of the particles rather than selecting particularly well-formed particles for bonding. Three-membered rings are absent: the fraction of bond angles near $60^\circ$, characteristic of three-membered rings, remains below $0.5\%$ for all state points.

\subsection{Disorder frustrates ring closure}
\label{sec:rings}

\begin{figure*}[tb]
    \centering
    \includegraphics[width=\textwidth]{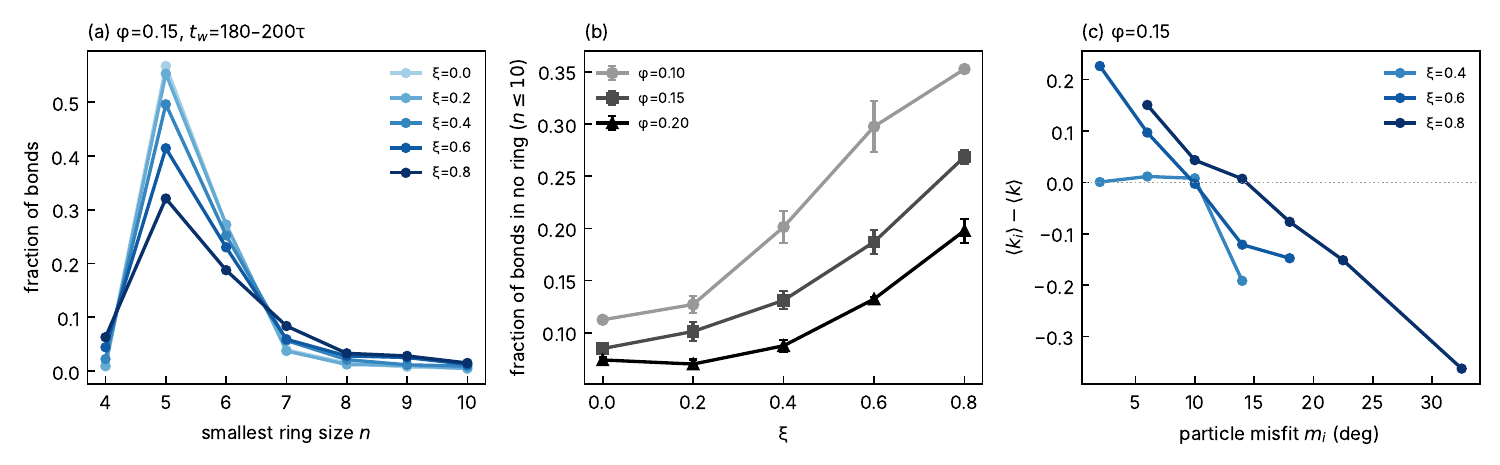}
    \caption{Rings and particle misfit at $t_w=180$--$200\,\tau$. (a) Distribution of the size $n$ of the smallest ring containing a bond at $\phi=0.15$. (b) Fraction of ring-free bonds (no ring with $n\leq10$) as a function of $\xi$ for the three volume fractions. (c) Mean number of bonds of particles with misfit $m_i$, relative to the system average, at $\phi=0.15$; particles are binned by $m_i$ within each run, and the curves are averaged over three runs. Error bars in (b) are standard errors over three runs.}
    \label{fig:rings}
\end{figure*}

The amorphous networks are rich in small rings [Fig.~\ref{fig:rings}(a)]. In the ideal network at $\phi=0.15$, $57\%$ of the bonds belong to a five-membered ring and $27\%$ to a six-membered ring, the ring size of the diamond lattice, and only $8.5\%$ of the bonds are ring-free. The network is thus a closely knit, predominantly five-membered random tetrahedral network rather than a tree of branched chains. Disorder changes this topology. At $\xi=0.8$ the fraction of bonds in five-membered rings drops to $32\%$, the fraction in six-membered rings to $19\%$, and the fraction of particles that belong to a six-membered ring from $0.44$ to $0.26$; four-membered rings and rings with seven to ten members become more frequent. Most importantly, the fraction of ring-free bonds increases with $\xi$ at all densities [Fig.~\ref{fig:rings}(b)], from $0.11$ to $0.35$ at $\phi=0.10$, from $0.085$ to $0.27$ at $\phi=0.15$, and from $0.074$ to $0.20$ at $\phi=0.20$. Like the connectivity, the ring statistics change little up to $\xi=0.2$.

Closing a ring requires that the bond directions of all particles along the ring fit together. A ring of ideal tetrahedral particles closes with small rotations of its members, while a ring of disordered particles generally does not, and the free ends of the would-be ring remain unbonded or bond elsewhere. One might ask whether the bonds are lost mainly at the most distorted particles. We characterize the shape of each particle by its misfit $m_i$, the rms deviation of its six patch--patch angles from the tetrahedral angle. Within a given network, particles with larger misfit indeed form fewer bonds [Fig.~\ref{fig:rings}(c)]: at $\xi=0.8$ and $\phi=0.15$, particles with $m_i=25$--$40^\circ$ have $0.36$ bonds fewer than the average. The correlation between $k_i$ and $m_i$ is, however, weak (correlation coefficients $-0.06$ to $-0.09$ at $\xi=0.8$). A linear fit of $k_i$ against $m_i$ within each run gives a slope of $-0.16$ bonds per $10^\circ$ at $\phi=0.15$; multiplied by the mean misfit at $\xi=0.8$ ($13.3^\circ$), it accounts for about half of the decrease of $\langle k\rangle$ between $\xi=0$ and $0.8$ (between one quarter at $\phi=0.10$ and two thirds at $\phi=0.20$). The remainder is a collective effect: a well-formed particle in a network of distorted particles also loses bonds, because the rings it would close with its neighbors no longer fit.

\subsection{Bond kinetics and particle mobility}

\begin{figure}[tb]
    \centering
    \includegraphics[width=\columnwidth]{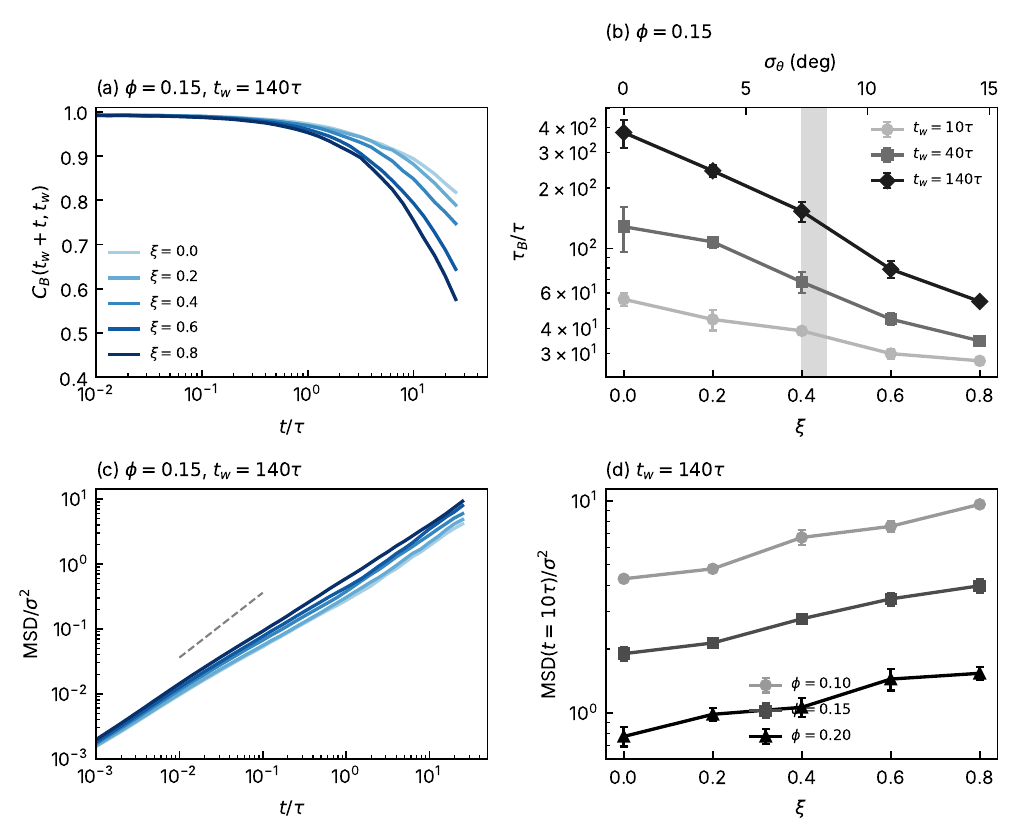}
    \caption{Dynamics of the networks. (a) Bond autocorrelation function $C_B(t_w+t,t_w)$ at $\phi=0.15$ and $t_w=140\,\tau$ for the five values of $\xi$. (b) Bond lifetime $\tau_B$ from stretched-exponential fits to $C_B$ at $\phi=0.15$ for three waiting times, as a function of $\xi$ and $\sigma_\theta$; the gray band marks the bond angular width $\theta_b$. Values of $\tau_B$ above $25\,\tau$ are extrapolations beyond the largest lag time analyzed. (c) MSD at $\phi=0.15$ and $t_w=140\,\tau$ (colors as in (a)); the dashed line has slope $1$. (d) MSD at $t=10\,\tau$ as a function of $\xi$ for the three volume fractions at $t_w=140\,\tau$.}
    \label{fig:dynamics}
\end{figure}

Bonds break and reform on the simulated time scales [Fig.~\ref{fig:dynamics}(a)]. The bond autocorrelation function decays in a stretched manner, with exponents $\beta$ between $0.60$ and $0.86$; $\beta$ is smaller for the ideal and older networks. Disorder speeds up the decay of $C_B$ considerably. At $\phi=0.15$, the bond lifetime decreases from $56\,\tau$ to $28\,\tau$ at $t_w=10\,\tau$ and from about $380\,\tau$ to $55\,\tau$ at $t_w=140\,\tau$ when $\xi$ increases from $0$ to $0.8$ [Fig.~\ref{fig:dynamics}(b)]. Like the connectivity, the bond lifetime ages, and the aging is much weaker in the disordered networks: between $t_w=10$ and $140\,\tau$, $\tau_B$ grows by a factor of about seven at $\xi=0$ but only by a factor of two at $\xi=0.8$. The same trends are found at the other densities; at $t_w=140\,\tau$, $\tau_B$ decreases from about $175\,\tau$ to $30\,\tau$ at $\phi=0.10$ and from about $430\,\tau$ to $79\,\tau$ at $\phi=0.20$.

Within the analysis windows the particles move by up to several diameters, and the MSD is subdiffusive, with an effective exponent between $0.71$ and $0.94$ for $1\,\tau<t<25\,\tau$ [Fig.~\ref{fig:dynamics}(c)]. At all densities the mobility increases with disorder: the MSD at $t=10\,\tau$ grows from $4.3$ to $9.6\,\sigma^2$ at $\phi=0.10$, from $1.9$ to $4.0\,\sigma^2$ at $\phi=0.15$, and from $0.8$ to $1.5\,\sigma^2$ at $\phi=0.20$ between $\xi=0$ and $0.8$ ($t_w=140\,\tau$) [Fig.~\ref{fig:dynamics}(d)]. Patch-placement disorder thus fluidizes the network: a network built from imperfect particles is less connected, its bonds are shorter lived, and its particles are more mobile.

\subsection{Connectivity controls the dynamics}

\begin{figure}[tb]
    \centering
    \includegraphics[width=\columnwidth]{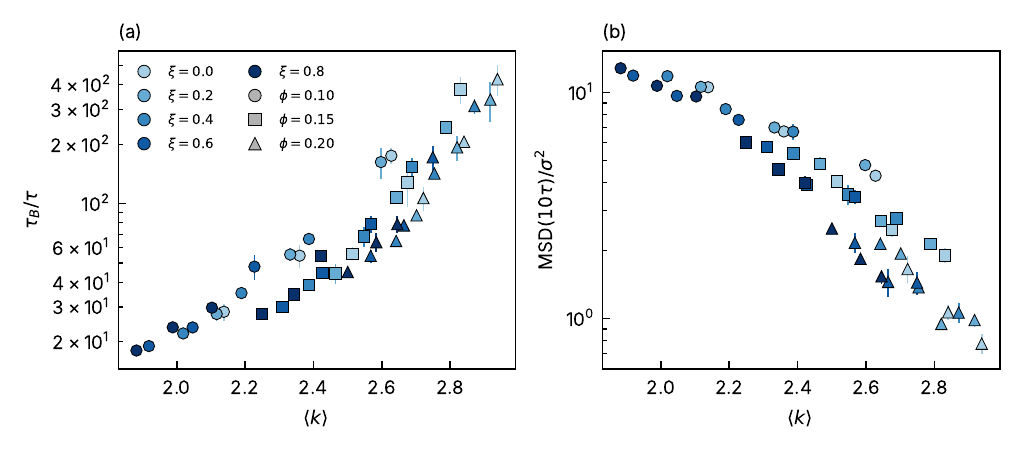}
    \caption{(a) Bond lifetime $\tau_B$ and (b) MSD at $t=10\,\tau$ as functions of the mean number of bonds per particle $\langle k\rangle$ in the analysis window, for all disorder strengths (colors), volume fractions (symbols), and waiting times $t_w=10$, $40$, and $140\,\tau$. At each volume fraction, the data for different $\xi$ and $t_w$ fall onto a single curve.}
    \label{fig:connectivity}
\end{figure}

The faster dynamics of the disordered networks could have two origins. Displaced patches could strain the bonds and lower their energy barrier for breaking, or disorder could act only indirectly, by reducing the number of bonds that hold a particle in place. Two observations favor the second scenario.

First, the energy per bond does not depend on the disorder. Averaged over the last $50\,\tau$ of the simulations, the patch energy divided by the number of bonds is $-0.865\,\epsilon$ for the ideal system and changes by less than $0.3\%$ (i.e., by less than $0.05\,k_BT$) up to $\xi=0.8$ at all densities. Bonds between disordered particles are therefore not measurably strained; the frustration of the bonding geometry is relieved by leaving patches unbonded rather than by distorting the bonds that are formed.

Second, the bond lifetime and the mobility are determined by the connectivity. Figure~\ref{fig:connectivity} shows $\tau_B$ and the MSD at $t=10\,\tau$ for all disorder strengths and waiting times as functions of the mean coordination $\langle k\rangle$ in the corresponding analysis window. At each volume fraction, the data collapse onto a single curve, although they span an order of magnitude in $\tau_B$. A smooth fit of $\log\tau_B$ and $\log\langle\Delta r^2(10\,\tau)\rangle$ as a function of $\langle k\rangle$ describes all points of a given $\phi$ with a root-mean-square deviation of $0.03$--$0.05$ decades, comparable to the statistical uncertainty. The residuals show at most a weak trend with $\xi$ (below $0.04$ decades), in the direction of slightly \emph{slower} bond dynamics of the disordered networks at equal connectivity, so that disorder does not accelerate the dynamics beyond its effect on $\langle k\rangle$. A disordered network that has aged for a long time is thus dynamically equivalent to a younger ideal network with the same connectivity. The aging of the dynamics, too, follows the aging of the connectivity: the weaker growth of $\tau_B$ with $t_w$ in the disordered systems is the counterpart of the slower growth of $\langle k\rangle$.

The connectivity of the surrounding network, rather than the number of bonds of the particle itself, is the relevant variable. Even particles with four bonds lose their bonds faster and are more mobile in disordered networks at the same waiting time; at $\phi=0.15$ and $t_w=140\,\tau$, the fraction of the bonds of four-coordinated particles that break within $10\,\tau$ increases from $5\%$ to $14\%$, and their MSD at $t=10\,\tau$ increases from $0.14$ to $0.63\,\sigma^2$, between $\xi=0$ and $0.8$. A four-coordinated particle is held in place by its neighbors, and in a disordered network these neighbors are themselves less connected.

\subsection{Equilibrium networks and Wertheim theory}
\label{sec:tpt1}

\begin{figure}[tb]
    \centering
    \includegraphics[width=\columnwidth]{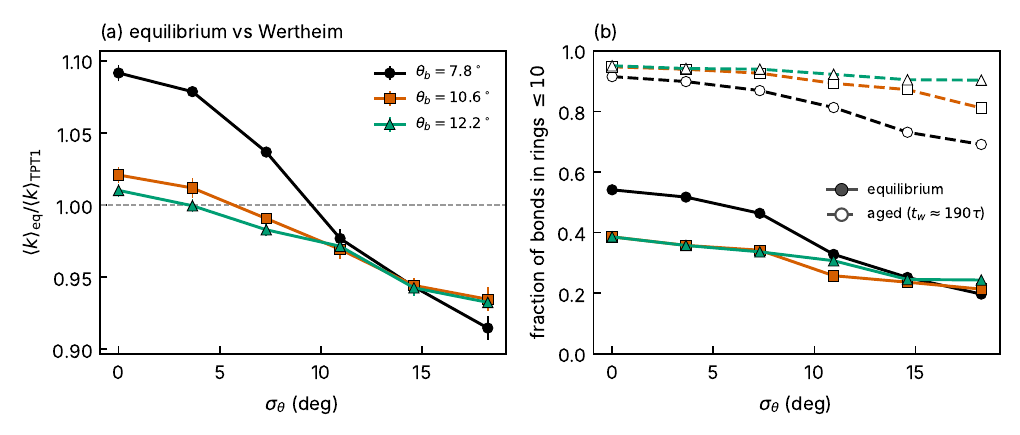}
    \caption{Equilibrium networks at $\phi=0.15$ for three bond widths $\theta_b$, with $\epsilon$ chosen such that TPT1 predicts nearly the same connectivity (Sec.~\ref{sec:widths}). (a) Equilibrium $\langle k\rangle$ divided by the TPT1 prediction as a function of $\sigma_\theta$. (b) Fraction of bonds that belong to a ring with at most ten members, in equilibrium (filled symbols, solid lines) and in the aging runs at $t_w\approx190\,\tau$ (open symbols, dashed lines). Error bars in (a) are standard errors over two runs.}
    \label{fig:tpt1}
\end{figure}

The networks studied so far age and never reach equilibrium. To separate the effect of disorder on the attainable connectivity from its effect on the kinetics of network formation, we turn to the equilibrium runs at weaker bond strengths (Sec.~\ref{sec:widths}), which also allow a direct comparison with Wertheim theory. Figure~\ref{fig:tpt1}(a) shows the equilibrium $\langle k\rangle$ relative to $\langle k\rangle_{\rm TPT1}$ for the three bond widths. For ideal particles, the simulations exceed the TPT1 prediction by $9\%$ for the reference model ($\theta_b=7.8^\circ$) and by only $1$--$2\%$ for the two wider models. With increasing disorder this excess disappears, and for $\sigma_\theta\gtrsim11^\circ$ the three curves coincide and fall below the TPT1 value, to $0.92$--$0.94\,\langle k\rangle_{\rm TPT1}$ at $\sigma_\theta=18^\circ$. Since TPT1 does not depend on the patch positions, the entire dependence on $\xi$ is an effect beyond first-order perturbation theory, i.e., of correlations between the bonds of different particles.

The ring statistics identify these correlations [Fig.~\ref{fig:tpt1}(b)]. In equilibrium, $54\%$ of the bonds of ideal particles of the reference model belong to rings with at most ten members, compared with $39\%$ for the two wider models, and in all three models the fraction of ring bonds decreases with disorder, to $20$--$24\%$ at $\sigma_\theta=18^\circ$. Across all $18$ equilibrium state points (three bond widths, six disorder strengths), the ratio $\langle k\rangle/\langle k\rangle_{\rm TPT1}$ is a linear function of the fraction $f_{\rm ring}$ of ring bonds,
\begin{equation}
\frac{\langle k\rangle}{\langle k\rangle_{\rm TPT1}} \simeq 0.83 + 0.48\,f_{\rm ring},
\label{eq:ringfit}
\end{equation}
with a correlation coefficient of $0.986$ and a root-mean-square deviation of $0.008$. The bonds that the simulations form in excess of TPT1 are thus the bonds that close rings, which first-order perturbation theory neglects~\cite{Tavares2012}, and patch disorder reduces the connectivity by suppressing ring closure. The relation is empirical, and its intercept, which would correspond to a ring-free network, should not be taken literally, since it also absorbs the approximations made in the TPT1 bonding volume. At equal TPT1 connectivity, the reference model closes more rings than the wider models. A likely reason is its larger bond energy ($15$ versus $13\,k_BT$ at equal $\Delta$), which favors the energetically driven closure of rings over the larger configurational entropy of open structures. In the aging networks at $\epsilon=16\,k_BT$, finally, more than $90\%$ of the bonds of ideal particles belong to rings [open symbols in Fig.~\ref{fig:tpt1}(b)], and $\langle k\rangle$ at $t_w=190\,\tau$ exceeds the equilibrium TPT1 value at the same $\epsilon$ by $20\%$ ($2.84$ versus $2.37$); the corresponding excesses for the wider models are $16\%$ and $10\%$.

Disorder also accelerates the equilibrium dynamics, in proportion to its effect on the connectivity. For the reference model, $\tau_B$ decreases from $13.8\,\tau$ to $7.0\,\tau$ and the MSD at $t=10\,\tau$ increases from $9.9$ to $13.3\,\sigma^2$ between $\xi=0$ and $1.0$, whereas for the wider models, whose connectivity changes less, $\tau_B$ decreases only from $5.2$ to $4.4\,\tau$ and from $4.8$ to $3.9\,\tau$.

\subsection{The bond width sets the disorder threshold}
\label{sec:res_widths}

\begin{figure}[tb]
    \centering
    \includegraphics[width=\columnwidth]{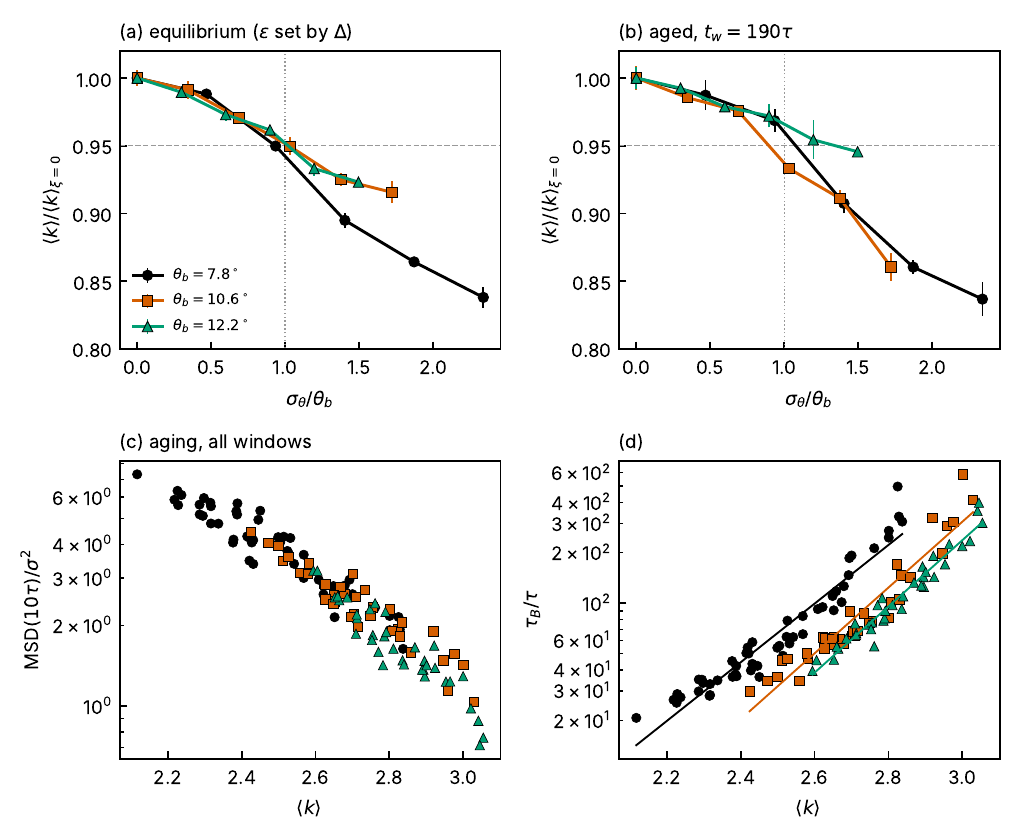}
    \caption{Dependence on the bond angular width $\theta_b$ ($\phi=0.15$). (a) Equilibrium $\langle k\rangle$ and (b) $\langle k\rangle$ of the aging networks at $t_w=190\,\tau$, normalized by their values for ideal particles, as functions of $\sigma_\theta/\theta_b$. The dashed lines mark a $5\%$ reduction. (c) MSD at $t=10\,\tau$ and (d) bond lifetime $\tau_B$ of the aging networks as functions of $\langle k\rangle$ for all $\xi$ and $t_w=10$, $40$, and $140\,\tau$ (one point per run and window). Lines in (d) are linear fits of $\log\tau_B$ for each $\theta_b$. Error bars in (a) and (b) are standard errors over two runs (three for the reference model at $\xi\leq0.8$ in (b)).}
    \label{fig:widths}
\end{figure}

If the disorder threshold is set by the bond width, the effect of disorder should depend on $\sigma_\theta/\theta_b$. Figure~\ref{fig:widths}(a) shows the equilibrium $\langle k\rangle$, normalized by its value for ideal particles, as a function of this ratio. For all three bond widths the connectivity is reduced by $5\%$ at $\sigma_\theta/\theta_b = 0.93$, $1.02$, and $1.02$ ($\sigma_\theta = 7.3^\circ$, $10.9^\circ$, and $12.4^\circ$), confirming that the onset of the effect scales with the bond width. The magnitude of the reduction, however, does not scale: at $\xi=1.0$ the connectivity is reduced by $16\%$ for the reference model but by only $8\%$ for the two wider models. This difference is accounted for by the ring excess of Sec.~\ref{sec:tpt1}; the reference model has more ring-closing bonds to lose, and at large disorder all three models reach the same connectivity relative to TPT1 [Fig.~\ref{fig:tpt1}(a)]. In the aging networks [Fig.~\ref{fig:widths}(b)], the $5\%$ reduction is reached at $\sigma_\theta/\theta_b = 1.08$, $0.90$, and $1.34$; for the widest model, the reduction remains small ($5\%$ at $\xi=1.0$) and the crossing is correspondingly uncertain. The data are therefore consistent with a threshold $\sigma_\theta\approx\theta_b$ both in and out of equilibrium.

Wider bonds also change how the dynamics depends on the connectivity [Figs.~\ref{fig:widths}(c) and \ref{fig:widths}(d)]. The MSD at $t=10\,\tau$ of the three models falls onto a single curve as a function of $\langle k\rangle$: relative to a fit to the reference model, the data of the wider models deviate on average by $-0.01$ and $-0.06$ decades. The particle mobility is thus determined by the connectivity irrespective of the bond width. The bond lifetime, by contrast, collapses for each bond width separately, with a root-mean-square deviation of $0.06$--$0.10$ decades and nearly the same slope, $d\log_{10}\tau_B/d\langle k\rangle = 1.8$--$2.0$, but bonds of the wider models live shorter at equal connectivity, by $0.34$ and $0.52$ decades. Since the lifetimes of isolated dimer bonds were matched, this difference reflects the network environment: wider bonds tolerate larger fluctuations of the local geometry, which presumably facilitates the exchange of bonds between neighbors.

\section{Discussion}

Our results single out the angular width of a bond as the relevant scale for patch-placement disorder. Disorder with $\sigma_\theta$ below $\theta_b$ leaves the network essentially unchanged, and simulations with three bond widths confirm that the onset of the effect occurs at $\sigma_\theta\approx\theta_b$. For experimental patchy colloids, this means that the precision with which patches must be placed is not set by the tetrahedral geometry itself, i.e., by $\theta_{\max}\approx55^\circ$, but by the much smaller angular range of a bond. This is consistent with the robustness of crystallization reported by Romano \textit{et al.}~\cite{Romano2014}: in their Kern--Frenkel model the patch half-width is $11$--$16^\circ$, and crystallization is lost only for displacements of about $20^\circ$, i.e., again when the disorder becomes comparable to the angular range of a bond. Our results show that the same scale governs the connectivity and the dynamics of the amorphous network. Particles with narrower bonds are accordingly more sensitive to a given scatter of the patch positions, and in the present models they are also more strongly affected above the threshold, because they gain more bonds by closing rings.

The mechanism by which disorder reduces the connectivity is the frustration of ring closure. Tetrahedral networks of ideal particles are dominated by five- and six-membered rings, and the bonds that close these rings raise the connectivity above the TPT1 prediction. A ring closes only if the bond directions of all its members fit together, and disordered particles rarely satisfy this condition. The excess over TPT1 is therefore lost first, and the equilibrium connectivity of all models follows a single linear relation with the fraction of ring bonds [Eq.~\eqref{eq:ringfit}]. This picture also explains why the per-particle misfit accounts for only part of the loss of bonds: ring closure is a collective property of several particles, so that even well-formed particles lose bonds in a network of distorted ones. It also substantiates the suggestion of Bianchi \textit{et al.} that rings reduce the efficiency of bonding in particles with random patch arrangements~\cite{Bianchi2008}: here the patches are displaced only slightly from the ideal tetrahedral directions, and the loss of ring-closing bonds can be followed continuously as a function of the disorder. It further suggests that theories which include ring formation, such as the extensions of Wertheim theory to rings developed for chain-forming particles~\cite{Tavares2012}, could account for the effect of disorder through a disorder-dependent probability of closing a ring.

The effect of disorder requires that bonds can break. In networks with $\epsilon=20\,k_BT$, whose bonds practically do not break on the simulated time scale, the connectivity is reduced by only $3\%$ at $\xi=0.8$, the fraction of ring-free bonds barely changes, and the small difference to the ideal network decreases rather than grows with $t_w$ (Appendix~\ref{app:e20}). The energy per bond is again independent of $\xi$, so that the frustrated rings are not closed by straining bonds. Rather, closing a ring of disordered particles requires a rare, simultaneous alignment of several particles and is therefore penalized in free energy, not in energy. When bonds are reversible, such rings reopen and the network relaxes toward the lower connectivity favored in equilibrium, consistent with the equilibrium results of Sec.~\ref{sec:tpt1}. When bonds are irreversible, rings closed by chance remain closed. The precision required for the patch positions therefore depends on how the structure is assembled. Under reversible, near-equilibrium assembly, which is generally needed to anneal defects and to reach well-defined structures, the patch scatter must stay below $\theta_b$. Under fast, irreversible aggregation, the connectivity is tolerant to imprecise patches, but the network topology is then frozen by the kinetics. This trade-off is relevant to the design of assembly protocols, e.g., temperature programs, for patchy-particle building blocks in bottom-up fabrication, which we leave for future work.

Beyond the threshold, disorder fluidizes the network, but it does so in a simple way. Because the bond energy is unchanged and the mobility collapses as a function of the connectivity, the effect of disorder on the dynamics can be predicted from its effect on $\langle k\rangle$. The bond lifetime, too, is a function of $\langle k\rangle$ for a given bond width, while its absolute value depends on the bond width even when the lifetimes of isolated bonds are matched. Disorder limits the number of bonds that can be formed simultaneously, so that the network of imperfect particles saturates at a lower connectivity and ages more slowly. This is reminiscent of the effect of size polydispersity in dense suspensions, which frustrates crystallization and keeps the system fluid~\cite{Pusey1986, Zaccarelli2007}, and of the role of bond flexibility, which controls the competition between ordered and disordered tetrahedral networks~\cite{Smallenburg2013}. Here, the frustration acts on the ring topology of a low-density network rather than on its packing.

Dynamical heterogeneity in these networks is weak (Appendix~\ref{app:chi4}). The four-point susceptibility reaches at most $\chi_4^*\approx5$ for $a=0.3\,\sigma$ and remains below $0.6$ for $a=1.0\,\sigma$, and its peak value, like the relaxation times, increases with the connectivity. We therefore find no evidence for large cooperatively rearranging regions in the ideal network that would be removed by disorder; within the present system size, the effect of disorder is captured by the mean connectivity.

Several limitations of the present study should be noted. The aging simulations use a bond strength for which bonds break on the simulated time scales ($\epsilon=14.4$--$16\,k_BT$), and the equilibrium simulations use somewhat weaker bonds; for much stronger bonds the networks are effectively irreversible over the simulated times, and, as shown for $\epsilon=20\,k_BT$ in Appendix~\ref{app:e20}, the effect of disorder on the connectivity largely disappears. The aging networks keep evolving up to the longest waiting time, and for the most connected systems the bond lifetime exceeds the length of the analysis windows. The bond width was varied at a single volume fraction and with two runs per state point, so that the thresholds of the individual models carry statistical uncertainties, which are small in equilibrium but reach about $0.3$ in $\xi$ for the widest model in the aging runs. The system size ($N=1000$) and the number of independent runs limit the accuracy of fluctuation-based quantities such as $\chi_4$ and do not allow a finite-size analysis of the fluctuation-based quantities~\cite{Karmakar2009, Flenner2010}; for the ideal particles, a comparison with $N=8000$ shows that the percolation threshold is insensitive to the system size~\cite{Kimura2026emses}; rings with more than ten members are not resolved by our ring analysis. Hydrodynamic interactions, which affect the kinetics of colloidal gelation, are neglected.

\section{Conclusions}

We have studied how random displacements of the patches from their ideal tetrahedral directions affect the formation, aging, and dynamics of reversible networks of patchy colloids. Disorder becomes relevant when the angular scatter of the patch directions exceeds the angular width $\theta_b$ of a bond, and this threshold scales with $\theta_b$ when the bond width is varied. Beyond the threshold, disorder reduces the number of bonds per particle, broadens the bond-angle distribution, slows down the aging of the connectivity, and at low density begins to break up the percolating network. The mechanism is the frustration of ring closure: the five- and six-membered rings that dominate networks of ideal particles, and the bonds in excess of Wertheim's first-order theory that they provide, are lost first, and the equilibrium connectivity relative to TPT1 is a linear function of the fraction of ring bonds for all disorder strengths and bond widths. The bonds of disordered networks are shorter lived and the particles more mobile, but the energy of individual bonds is unchanged, and at a given volume fraction the mobility collapses onto a single function of the mean connectivity. Patch-placement disorder therefore fluidizes tetrahedral networks by limiting the rings, and hence the connectivity, that a frustrated bonding geometry allows, rather than by weakening the bonds. This effect relies on bond reversibility: for effectively irreversible bonds the connectivity is almost insensitive to the disorder. For the design of patchy colloids, this implies that the patch positions need to be controlled to within the angular range of the bonds, that imperfections below this range are tolerated without measurable consequences, and that particles with narrow, strongly directional bonds are the most sensitive to imperfect patch placement whenever the structure is assembled under reversible conditions.

\begin{acknowledgments}
The author would like to thank Mr. Cl\'ement Geoffroy for fruitful discussions.
\end{acknowledgments}

\appendix

\section{Four-point susceptibility}
\label{app:chi4}

\begin{figure}[tb]
    \centering
    \includegraphics[width=\columnwidth]{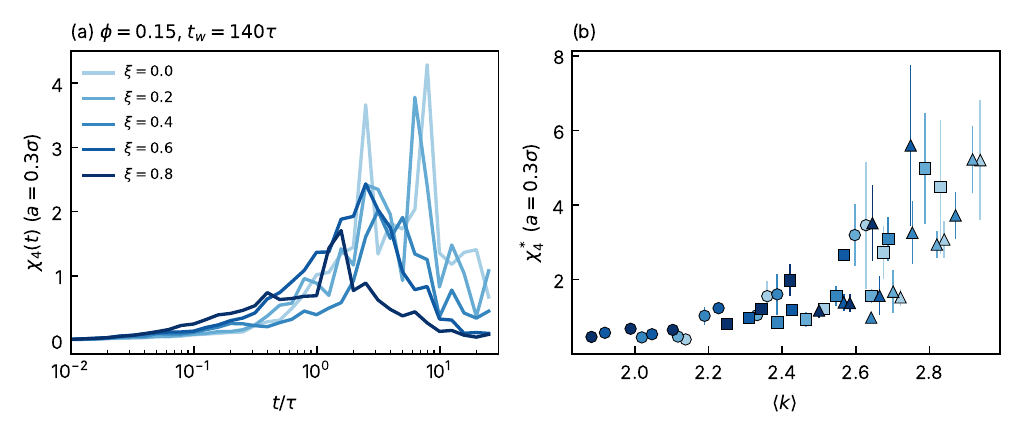}
    \caption{(a) Four-point susceptibility $\chi_4(t)$ for $a=0.3\,\sigma$ at $\phi=0.15$ and $t_w=140\,\tau$ (colors as in Fig.~\ref{fig:structure}). (b) Peak value $\chi_4^*$ as a function of $\langle k\rangle$ for all state points and waiting times (symbols as in Fig.~\ref{fig:connectivity}).}
    \label{fig:chi4}
\end{figure}

Figure~\ref{fig:chi4}(a) shows $\chi_4(t)$ for $a=0.3\,\sigma$. Its peak occurs at times of order $\tau$, much shorter than the bond lifetime, and reflects the local motion of particles within the network. The peak height is small, $\chi_4^*\lesssim5$, and increases with the connectivity in the same way for all $\xi$ [Fig.~\ref{fig:chi4}(b)]. For $a=1.0\,\sigma$, which probes displacements comparable to the particle size, $\chi_4$ remains below $0.6$ at all state points. Because $\chi_4$ is estimated from time origins within a single window of each run, its absolute values carry a considerable uncertainty, and we use it only to compare state points.

\section{Effectively irreversible bonds ($\epsilon=20\,k_BT$)}
\label{app:e20}

\begin{figure}[tb]
    \centering
    \includegraphics[width=\columnwidth]{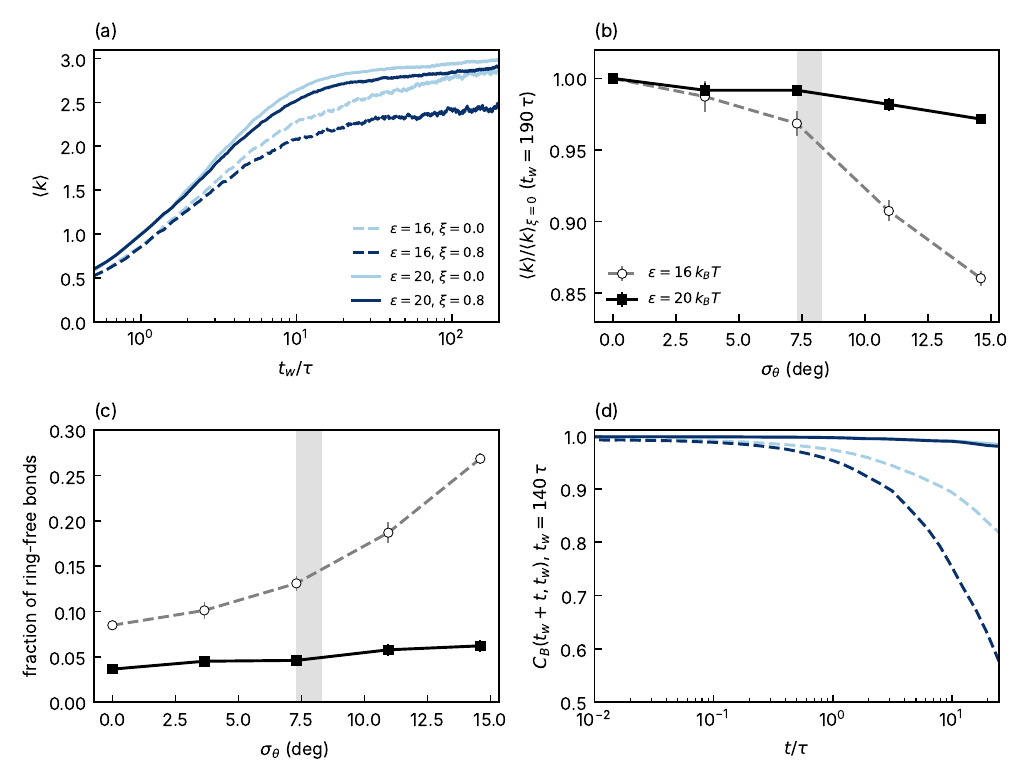}
    \caption{Comparison of $\epsilon=20\,k_BT$ (solid lines, filled symbols) with $\epsilon=16\,k_BT$ (dashed lines, open symbols) at $\phi=0.15$. (a) $\langle k\rangle$ as a function of $t_w$ for $\xi=0$ (light) and $0.8$ (dark). (b) $\langle k\rangle$ at $t_w=190\,\tau$ normalized by its value for $\xi=0$ and (c) fraction of ring-free bonds at $t_w=180$--$200\,\tau$, as functions of $\sigma_\theta$; the gray band marks $\theta_b$. (d) Bond autocorrelation function at $t_w=140\,\tau$ for $\xi=0$ and $0.8$. Error bars are standard errors over three runs.}
    \label{fig:e20}
\end{figure}

Figure~\ref{fig:e20} compares networks with $\epsilon=20\,k_BT$ with the production runs at $\epsilon=16\,k_BT$. With the stronger bonds, the connectivity grows faster after the quench and reaches $\langle k\rangle=2.98$ for ideal particles at $t_w=190\,\tau$ [Fig.~\ref{fig:e20}(a)]. The bonds practically do not break: $98\%$ of the bonds present at $t_w=140\,\tau$ are also present $25\,\tau$ later [Fig.~\ref{fig:e20}(d)], compared with $82\%$ ($\xi=0$) and $58\%$ ($\xi=0.8$) for $\epsilon=16\,k_BT$, and the MSD at $t=10\,\tau$ is only $0.16$--$0.21\,\sigma^2$, without a systematic dependence on $\xi$. In this regime the particle mobility is limited by the bond lifetime, and the collapse of the mobility as a function of $\langle k\rangle$ found for $\epsilon=16\,k_BT$ does not extend to these networks.

Disorder has only a small effect on the connectivity of these networks [Fig.~\ref{fig:e20}(b)]: $\langle k\rangle$ at $t_w=190\,\tau$ decreases from $2.98$ to $2.90$ ($3\%$) between $\xi=0$ and $0.8$, compared with $14\%$ for $\epsilon=16\,k_BT$. The relative difference is largest early after the quench ($4.5\%$ at $t_w=10\,\tau$) and decreases afterwards, whereas it grows with $t_w$ for $\epsilon=16\,k_BT$. Almost all bonds belong to rings at all $\xi$ [Fig.~\ref{fig:e20}(c)]: the fraction of ring-free bonds increases only from $0.036$ to $0.062$. Disorder still changes the ring statistics, reducing the fraction of bonds in five-membered rings from $0.60$ to $0.41$ in favor of four-membered rings and rings with seven to ten members, but it no longer prevents rings from closing. The patch energy per bond is $-0.879\,\epsilon$ and changes by less than $0.2\%$ up to $\xi=0.8$, and the core repulsion energy per bond increases by only $0.03\,k_BT$, as for $\epsilon=16\,k_BT$; the rings formed by disordered particles are therefore not held together by strained bonds. These results show that the loss of connectivity discussed in the main text is a consequence of bond reversibility: it reflects the free-energy penalty for closing frustrated rings, which becomes irrelevant when bonds, once formed, do not break.

\section*{Data availability}
The simulation code and the data that support the findings of this article are available from the author upon reasonable request.

\bibliography{mypaper_v4}

@PREAMBLE{
 "\providecommand{\noopsort}[1]{}"
 # "\providecommand{\singleletter}[1]{#1}%"
}

@article{Glotzer2007,
  author  = {Glotzer, Sharon C. and Solomon, Michael J.},
  title   = {Anisotropy of building blocks and their assembly into complex structures},
  journal = {Nature Materials},
  volume  = {6},
  number  = {8},
  pages   = {557--562},
  year    = {2007},
  doi     = {10.1038/nmat1949}
}

@article{Wang2012,
  author  = {Wang, Yufeng and Wang, Yu and Breed, Dana R. and Manoharan, Vinothan N. and Feng, Lang and Hollingsworth, Andrew D. and Weck, Marcus and Pine, David J.},
  title   = {Colloids with valence and specific directional bonding},
  journal = {Nature},
  volume  = {491},
  number  = {7422},
  pages   = {51--55},
  year    = {2012},
  doi     = {10.1038/nature11564}
}

@article{Bianchi2006,
  author  = {Bianchi, Emanuela and Largo, Julio and Tartaglia, Piero and Zaccarelli, Emanuela and Sciortino, Francesco},
  title   = {Phase diagram of patchy colloids: Towards empty liquids},
  journal = {Physical Review Letters},
  volume  = {97},
  number  = {16},
  pages   = {168301},
  year    = {2006},
  doi     = {10.1103/PhysRevLett.97.168301}
}

@article{Smallenburg2013,
  author  = {Smallenburg, Frank and Sciortino, Francesco},
  title   = {Liquids more stable than crystals in particles with limited valence and flexible bonds},
  journal = {Nature Physics},
  volume  = {9},
  number  = {9},
  pages   = {554--558},
  year    = {2013},
  doi     = {10.1038/nphys2693}
}

@article{Smallenburg2014,
  author  = {Smallenburg, Frank and Filion, Laura and Sciortino, Francesco},
  title   = {Erasing no-man's land by thermodynamically stabilizing the liquid--liquid transition in tetrahedral particles},
  journal = {Nature Physics},
  volume  = {10},
  number  = {9},
  pages   = {653--657},
  year    = {2014},
  doi     = {10.1038/nphys3030}
}

@article{DeMichele2006,
  author  = {De Michele, Cristiano and Gabrielli, Simone and Tartaglia, Piero and Sciortino, Francesco},
  title   = {Dynamics in the presence of attractive patchy interactions},
  journal = {The Journal of Physical Chemistry B},
  volume  = {110},
  number  = {15},
  pages   = {8064--8079},
  year    = {2006}
}

@article{Wertheim1984,
  author  = {Wertheim, M. S.},
  title   = {Fluids with highly directional attractive forces. {I}. {S}tatistical thermodynamics},
  journal = {Journal of Statistical Physics},
  volume  = {35},
  number  = {1},
  pages   = {19--34},
  year    = {1984}
}

@article{Kern2003,
  author  = {Kern, Norbert and Frenkel, Daan},
  title   = {Fluid--fluid coexistence in colloidal systems with short-ranged strongly directional attraction},
  journal = {The Journal of Chemical Physics},
  volume  = {118},
  number  = {21},
  pages   = {9882--9889},
  year    = {2003},
  doi     = {10.1063/1.1569473}
}

@article{Gong2017,
  author  = {Gong, Zhe and Hueckel, Theodore and Yi, Gi-Ra and Sacanna, Stefano},
  title   = {Patchy particles made by colloidal fusion},
  journal = {Nature},
  volume  = {550},
  number  = {7675},
  pages   = {234--238},
  year    = {2017},
  doi     = {10.1038/nature23901}
}

@article{Kraft2012,
  author  = {Kraft, Daniela J. and Ni, Ran and Smallenburg, Frank and Hermes, Michiel and Yoon, Kisun and Weitz, David A. and van Blaaderen, Alfons and Groenewold, Jan and Dijkstra, Marjolein and Kegel, Willem K.},
  title   = {Surface roughness directed self-assembly of patchy particles into colloidal micelles},
  journal = {Proceedings of the National Academy of Sciences},
  volume  = {109},
  number  = {27},
  pages   = {10787--10792},
  year    = {2012},
  doi     = {10.1073/pnas.1116820109}
}

@article{Immink2020,
  author  = {Immink, Jasper N. and Maris, J. J. Erik and Schurtenberger, Peter and Stenhammar, Joakim},
  title   = {Using patchy particles to prevent local rearrangements in models of non-equilibrium colloidal gels},
  journal = {Langmuir},
  volume  = {36},
  number  = {1},
  pages   = {419--425},
  year    = {2020},
  doi     = {10.1021/acs.langmuir.9b02675}
}

@article{Rovigatti2018,
  author  = {Rovigatti, Lorenzo and Russo, John and Romano, Flavio},
  title   = {How to simulate patchy particles},
  journal = {The European Physical Journal E},
  volume  = {41},
  number  = {5},
  pages   = {59},
  year    = {2018},
  doi     = {10.1140/epje/i2018-11667-x}
}

@article{Russo2022,
  author  = {Russo, John and Leoni, Fabio and Martelli, Fausto and Sciortino, Francesco},
  title   = {The physics of empty liquids: from patchy particles to water},
  journal = {Reports on Progress in Physics},
  volume  = {85},
  number  = {1},
  pages   = {016601},
  year    = {2022},
  doi     = {10.1088/1361-6633/ac42d9}
}

@article{Neophytou2021,
  author  = {Neophytou, Andreas and Chakrabarti, Dwaipayan and Sciortino, Francesco},
  title   = {Facile self-assembly of colloidal diamond from tetrahedral patchy particles via ring selection},
  journal = {Proceedings of the National Academy of Sciences},
  volume  = {118},
  number  = {48},
  pages   = {e2109776118},
  year    = {2021},
  doi     = {10.1073/pnas.2109776118}
}

@article{He2020,
  author  = {He, Mingxin and Gales, Johnathon P. and Ducrot, {\'E}tienne and Gong, Zhe and Yi, Gi-Ra and Sacanna, Stefano and Pine, David J.},
  title   = {Colloidal diamond},
  journal = {Nature},
  volume  = {585},
  number  = {7826},
  pages   = {524--529},
  year    = {2020}
}

@article{Biffi2013,
  author  = {Biffi, Silvia and Cerbino, Roberto and Bomboi, Francesca and Paraboschi, Elvezia Maria and Asselta, Rosanna and Sciortino, Francesco and Bellini, Tommaso},
  title   = {Phase behavior and critical activated dynamics of limited-valence {DNA} nanostars},
  journal = {Proceedings of the National Academy of Sciences},
  volume  = {110},
  number  = {39},
  pages   = {15633--15637},
  year    = {2013},
  doi     = {10.1073/pnas.1304632110}
}

@article{Juarez2007,
  author  = {Ju{\'a}rez-Maldonado, R. and Ram{\'\i}rez-Gonz{\'a}lez, P. E. and Ch{\'a}vez-Rojo, M. A. and Medina-Noyola, M.},
  title   = {Simplified self-consistent theory of colloid dynamics},
  journal = {Physical Review E},
  volume  = {76},
  number  = {6},
  pages   = {062502},
  year    = {2007},
  doi     = {10.1103/PhysRevE.76.062502}
}

@article{Ramirez2009,
  author  = {Ram{\'\i}rez-Gonz{\'a}lez, P. E. and Medina-Noyola, M.},
  title   = {Glass transition in soft-sphere dispersions},
  journal = {Journal of Physics: Condensed Matter},
  volume  = {21},
  number  = {7},
  pages   = {075101},
  year    = {2009}
}

@article{Pusey1986,
  author  = {Pusey, P. N. and van Megen, W.},
  title   = {Phase behaviour of concentrated suspensions of nearly hard colloidal spheres},
  journal = {Nature},
  volume  = {320},
  number  = {6060},
  pages   = {340--342},
  year    = {1986}
}

@article{Zaccarelli2007,
  author  = {Zaccarelli, Emanuela},
  title   = {Colloidal gels: equilibrium and non-equilibrium routes},
  journal = {Journal of Physics: Condensed Matter},
  volume  = {19},
  number  = {32},
  pages   = {323101},
  year    = {2007}
}

@article{Lacevic2003,
  author  = {La{\v{c}}evi{\'c}, N. and Starr, F. W. and Schr{\o}der, T. B. and Glotzer, S. C.},
  title   = {Spatially heterogeneous dynamics investigated via a time-dependent four-point density correlation function},
  journal = {The Journal of Chemical Physics},
  volume  = {119},
  number  = {14},
  pages   = {7372--7387},
  year    = {2003}
}

@article{Berthier2011,
  author  = {Berthier, Ludovic and Biroli, Giulio},
  title   = {Theoretical perspective on the glass transition and amorphous materials},
  journal = {Reviews of Modern Physics},
  volume  = {83},
  number  = {2},
  pages   = {587--645},
  year    = {2011},
  doi     = {10.1103/RevModPhys.83.587}
}

@article{Flenner2010,
  author  = {Flenner, Elijah and Szamel, Grzegorz},
  title   = {Dynamic heterogeneity in a glass forming fluid: Susceptibility, structure factor, and correlation length},
  journal = {Physical Review Letters},
  volume  = {105},
  number  = {21},
  pages   = {217801},
  year    = {2010},
  doi     = {10.1103/PhysRevLett.105.217801}
}

@article{Karmakar2009,
  author  = {Karmakar, Smarajit and Dasgupta, Chandan and Sastry, Srikanth},
  title   = {Growing length and time scales in glass-forming liquids},
  journal = {Proceedings of the National Academy of Sciences},
  volume  = {106},
  number  = {10},
  pages   = {3675--3679},
  year    = {2009}
}

@article{Romano2014,
  author  = {Romano, Flavio and Russo, John and Tanaka, Hajime},
  title   = {Influence of patch-size variability on the crystallization of tetrahedral patchy particles},
  journal = {Physical Review Letters},
  volume  = {113},
  number  = {13},
  pages   = {138303},
  year    = {2014},
  doi     = {10.1103/PhysRevLett.113.138303}
}

@article{Russo2009,
  author  = {Russo, John and Tartaglia, Piero and Sciortino, Francesco},
  title   = {Reversible gels of patchy particles: Role of the valence},
  journal = {The Journal of Chemical Physics},
  volume  = {131},
  number  = {1},
  pages   = {014504},
  year    = {2009},
  doi     = {10.1063/1.3153843}
}

@article{Tavares2012,
  author  = {Tavares, J. M. and Rovigatti, L. and Sciortino, F.},
  title   = {Quantitative description of the self-assembly of patchy particles into chains and rings},
  journal = {The Journal of Chemical Physics},
  volume  = {137},
  number  = {4},
  pages   = {044901},
  year    = {2012},
  doi     = {10.1063/1.4737930}
}

@article{Kamp2020,
  author  = {Kamp, Marlous and de Nijs, Bart and van der Linden, Marjolein N. and de Feijter, Isja and Lefferts, Merel J. and Aloi, Antonio and Griffiths, Jack and Baumberg, Jeremy J. and Voets, Ilja K. and van Blaaderen, Alfons},
  title   = {Multivalent Patchy Colloids for Quantitative {3D} Self-Assembly Studies},
  journal = {Langmuir},
  volume  = {36},
  number  = {9},
  pages   = {2403--2418},
  year    = {2020},
  doi     = {10.1021/acs.langmuir.9b03863}
}

@article{Bianchi2017,
  author  = {Bianchi, Emanuela and Capone, Barbara and Coluzza, Ivan and Rovigatti, Lorenzo and van Oostrum, Peter D. J.},
  title   = {Limiting the valence: advancements and new perspectives on patchy colloids, soft functionalized nanoparticles and biomolecules},
  journal = {Physical Chemistry Chemical Physics},
  volume  = {19},
  number  = {30},
  pages   = {19847--19868},
  year    = {2017},
  doi     = {10.1039/c7cp03149a}
}

@article{Bianchi2008,
  author  = {Bianchi, Emanuela and Tartaglia, Piero and Zaccarelli, Emanuela and Sciortino, Francesco},
  title   = {Theoretical and numerical study of the phase diagram of patchy colloids: Ordered and disordered patch arrangements},
  journal = {The Journal of Chemical Physics},
  volume  = {128},
  number  = {14},
  pages   = {144504},
  year    = {2008},
  doi     = {10.1063/1.2888997}
}

@inproceedings{Kimura2026emses,
  author    = {Kimura, Yuto},
  title     = {Cluster growth and percolation of tetrahedral patchy colloids after a quench: A {B}rownian dynamics study},
  booktitle = {Proceedings of the 17th Eco-Energy and Materials Science and Engineering Symposium (EMSES 2026)},
  address   = {Bangkok, Thailand},
  year      = {2026},
  note      = {to be published}
}

@article{Corezzi2008,
  author  = {Corezzi, Silvia and De Michele, Cristiano and Zaccarelli, Emanuela and Fioretto, Daniele and Sciortino, Francesco},
  title   = {A molecular dynamics study of chemical gelation in a patchy particle model},
  journal = {Soft Matter},
  volume  = {4},
  pages   = {1173},
  year    = {2008},
  doi     = {10.1039/b719872h}
}

\end{document}